\documentclass[11pt,a4paper]{article}

\usepackage[a4paper,margin=2.5cm]{geometry}
\usepackage[T1]{fontenc}
\usepackage{amsmath}          % load before newtxmath
\usepackage{newtxtext}        % Times text, as in JFM
\usepackage{newtxmath}        % matching Times maths
\DeclareMathAlphabet{\mathsfbi}{T1}{qhv}{b}{it}   % bold italic sans for tensors, as in jfm.cls
\usepackage{upmath}           % not in TeX Live: came with the JFM template,
\usepackage{microtype}
\usepackage{graphicx}
\usepackage{booktabs}
\usepackage{setspace}
\usepackage[font=small,labelfont=bf]{caption}

\usepackage[round]{natbib}

\usepackage{authblk}
\providecommand{\Rey}{\mbox{\textit{Re}}}      % Reynolds number
\providecommand{\bnabla}{\boldsymbol{\nabla}}  % bold nabla
  {\par\medskip\noindent\small\textbf{Key words:}\ }%
  {\par}
\providecommand{\backsection}[2][]{%
  \par\medskip\noindent\textbf{#1.}\ #2\par}

\usepackage{hyperref}
\hypersetup{
    colorlinks = true,
    urlcolor   = blue,
    citecolor  = black,
}

\title{Self-organization of gyrotactic microalgae in Taylor vortex flow}

\author{J.W. Hurkmans}
\author{G.S.C. Bertrand}
\author{J.M.L. Moscatelli}
\author{G.E. Elsinga}
\author{D.S.W. Tam\thanks{Corresponding author:
  \href{mailto:D.S.W.Tam@tudelft.nl}{D.S.W.Tam@tudelft.nl}}}
\affil{Process \& Energy Department, Delft University of Technology,\protect\\
  Leeghwaterstraat 39, 2628 CB Delft, The Netherlands}

\date{}   % arXiv stamps the date in the margin; use \date{\today} if preferred

\begin{document}
\maketitle

\begin{abstract}
Microalgae encounter vortical flows on many scales, from the feeding currents of filter feeders to oceanic turbulence. Their swimming direction is set by gyrotaxis, a balance between the gravitational torque due to gravity aligning mechanisms such as bottom-heaviness and the viscous torque exerted by the local flow. We study how this balance shapes the spatial distribution of the unicellular green microalga \textit{Chlamydomonas reinhardtii} in a canonical vortical flow: steady, axisymmetric Taylor vortex flow. The spatial distribution of the algae relative to the vortex structures is determined through laser induced chlorophyll fluorescence for different flow conditions. Immotile algae remain homogeneously distributed in the flow, whereas motile cells accumulate in pronounced ring-like structures. Although adjacent counter-rotating vortices are mirror images of each other, they accumulate cells in markedly different, complementary patterns. One-way coupled stochastic particle simulations reproduce the inverted patterns for different flow conditions. Rotating gravity in the simulations to point radially inward or outward, so that it lies in the mirror plane between adjacent vortices, makes the two patterns mirror-symmetric, showing that the symmetry breaking stems from the gravitactic bias. We confirm this experimentally: radial illumination with green light adds a radial phototactic bias that partially restores the symmetry. Reducing the swimming speed in the simulations suppresses swimming-induced cross-streamline drift, which sharpens the rings and produces additional rings near the cylinder walls, while the complementarity persists. Our findings show that vortical flows actively shape the spatial dynamics of microalgae, with implications for how motile microalgae distribute in vortical marine environments.
\end{abstract}

\section{Introduction}
\label{sec:introduction}
Microalgae are unicellular photosynthetic microganisms that inhabit virtually every aquatic environment on Earth \citep{rusconi2015microbes}. They play a central role in the global carbon cycle: together with other phytoplanktonic species they account for approximately half of the global net primary production of oxygen through photosynthesis  \citep{field1998primary}. The ecological impact depends not only on their global abundance, but also on how they are distributed in space: Inhomogeneous clustering of cells can dramatically affect local ecology by changing nutrient uptake and triggering harmful algal bloom events \citep{nielsen1990effects,cowles1998small}.\\
Motility is at the origin of inhomogeneities of microalgae in aqueous environments. While immotile species are passively advected by ambient flows, motile microalgae have the ability to actively propel themselves inducing significant spatial heterogeneity compared to immotile species \citep{durham2013turbulence}. Self-propulsion among motile algae is achieved through various locomotion strategies such as periodic flagellar- and ciliary strokes \citep{lighthill1976flagellar,tam2011optimal,drescher2010direct,guasto2012fluid,goldstein2015green}. The direction of locomotion is generally not random, but determined by a balance of competing physical or physiological factors such as hydrodynamic stresses and responses to ambient stimuli such as light (phototaxis), chemical gradients (chemotaxis) and gravity (gravitaxis) \citep{guasto2012fluid,arrieta2017phototaxis,kessler1985hydrodynamic,javadi2020photo}. \\
Owing to the wide distribution across bodies of water, microalgae encounter a broad range of flow environments: From nearly still water to strong layers of shear \citep{rusconi2015microbes,woods1968wave}, feeding currents of predatory filter feeders \citep{pepper2021effect,kiorboe2011zooplankton}, wakes behind obstacles \citep{williamson1996vortex} and turbulence composed of vortical structures spanning many length scales \citep{jimenez1993structure,elsinga2017scaling}. In such complex flows, the spatial dynamics of many motile microalgae follow from gyrotaxis: a balance between the viscous torque exerted by the local vorticity (and for elongated cells, the strain-rate) and a gravitational torque arising from bottom-heaviness and shape-effects \citep{kessler1985hydrodynamic,pedley1992hydrodynamic,kage2020shape}. In the absence of flow, the gravitational torque rotates cells to align with the direction of gravity (gravitaxis), enabling vertical migration through the water column. The gravitactic stabilizing torque is characterized by the timescale $B$: the time it takes for a tilted cell to realign itself with gravity in the absence of flow. The competition of $B$ with the timescale of the viscous torque exerted by the flow determines the outcome of the blance: in quiescent water, cells predominately orient upright and swim upwards, whereas flows with large vorticity tends to overturn them continuously.\\
Gyrotactic microalgae have been at the center of studying the interplay between algal motility and fluid flow for decades. It was first recognized in \textit{bioconvection}, where thin layers of dense suspensions of gyrotactic algae spontaneously form self-sustained patterns akin to \textit{Rayleigh-Bénard} convection cells \citep{platt1961bioconvection,cole1974taylor,childress1975pattern,hill1989growth,bees2020advances}. Here, the motion of the initially stagnant suspension originates from motility-induced density differences. The first gyrotactic algal clustering phenomenon in imposed flows was demonstrated by \cite{kessler1985hydrodynamic} in his seminal work. He showed that in downwelling poiseuille flow, spherical gyrotactic cells strongly focus along the centerline, whereas in upwelling poiseuille flow they migrate peripherally to accumulate near the walls. This observation led to the formulation of a viscous torque model \citep{pedley1987orientation,pedley1990new} which remains the standard description for modeling gyrotactic particles in flow and has been coupled to direct numerical simulations (DNS) of turbulence to study clustering in complex turbulent flow environments \citep{zhan2014accumulation,borgnino2018gyrotactic,borgnino2019alignment,lovecchio2019chain}. \cite{durham2009disruption} performed experiments where spherical gyrotactic microalgea were exposed to a horizontal flow whose shear varied with depth. In regions of low shear, cells migrate upwards unhindered, but where the shear is sufficiently large such that the viscous hydrodynamic torque overcomes gravitational stabilization, microalgae start to tumble continuously and accumulate in thin layers, a mechanism dubbed \textit{gyrotactic trapping}. Experiments in other unidirectional flows have since shown that the cell distribution is strongly affected by cell morphology in high shear regions \citep{chengala2013microalga,barry2015shear}, and that in horizontal channel flow, phototaxis can exert an orientational bias similar to gravity, focusing microalgae towards the channel centre when a light source is placed upstream  \citep{garcia2013light,martin2016photofocusing}. \\
Experimental studies of spherical gyrotactic microalgae in complex, vortical flows remain rare. \citet{durham2013turbulence} exposed spherical gyrotactic microalgae to a cavity-driven vortical flow and found that motility generated strong patchiness within the vortices, with cells preferentially sampling downwelling regions, whereas non-motile cells remained randomly distributed. \citet{cencini2016centripetal} showed that gyrotactic cells in solid-body rotation experience a centripetal acceleration that can exceed gravitational acceleration, driving them towards the axis of rotation. The centripetal mechanism suggests that in highly turbulent flows, gyrotactic cells may accumulate in vortex cores. \\
Numerical and theoretical studies are more common. In steady, laminar cellular vortical flows, gyrotaxis produces a variety of accumulation regimes, depending on the cells' swimming speed and orientational stability relative to the flow \citep{durham2011gyrotaxis}. In turbulent flows, theory and direct numerical simulations show that spherical gyrotactic cells form intense small-scale patchiness and congregate in downwelling regions of the velocity field \citep{durham2013turbulence,de2014turbulent,gustavsson2016preferential,cencini2019gyrotactic}, consistent with the experimental observations of \citet{durham2013turbulence}.\\
In this work, we study spherical gyrotactic microalgae experimentally in Taylor-Couette flow, a canonical vortical flow that gives access to a wide range of vortical flow states within a single geometry. Taylor-Couette systems, consisting of two concentric rotating cylinders, were first used as a viscometer to measure the viscosity of fluids \citep{donnelly1991taylor}. It was first reported by \cite{mallock1896experiments} that the flow in the annulus appeared unstable for large annulus gaps and high rotation rates. It was G.I. Taylor in 1923 who used linear stability analysis to predict the onset of this instability in the flow characterized by an axisymmetric toirodal secondary flow, now known as \textit{Taylor vortices} \citep{taylor1923viii}. Subsequent work revealed a rich variety of flow states, including modulated wavy vortex flow, spiral turbulence and featureless turbulence \citep{andereck1986flow}. Taylor-Couette flow has since become a model system to study hydrodynamic instabilities, turbulence and particle laden flows, however thusfar only for passive particles \citep{grossmann2016high}. \\
In this work, we expose the unicellular gyrotactic green algae \textit{Chlamydomonas reinhardtii} to Taylor vortices and investigate how they distribute within the imposed vortex structures. \textit{C.~reinhardtii} is a widely used model organism for microswimmer dynamics \citep{harris2001chlamydomonas,goldstein2015green}. It has a nearly spherical body with a diameter of approximately $10\,\upmu$m and is propelled by two flagella beating in a breaststroke-like pattern at speeds of $O(10-100)\,\upmu$m\,s$^{-1}$. Besides being gyrotactic, \textit{C.~reinhardtii} are phototactic enabled by a light-sensitive eyespot. Experiments are performed to determine how the algae distribute within the vortex structures, and are compared with simulations of a stochastic Lagrangian model of self-propelled, gyrotactic point particles in Taylor vortices.

\section{Methodology}
\label{sec:problemformulation}

\subsection{Taylor-Couette flow}
\begin{figure}
  \centerline{\includegraphics[width=13.5cm]{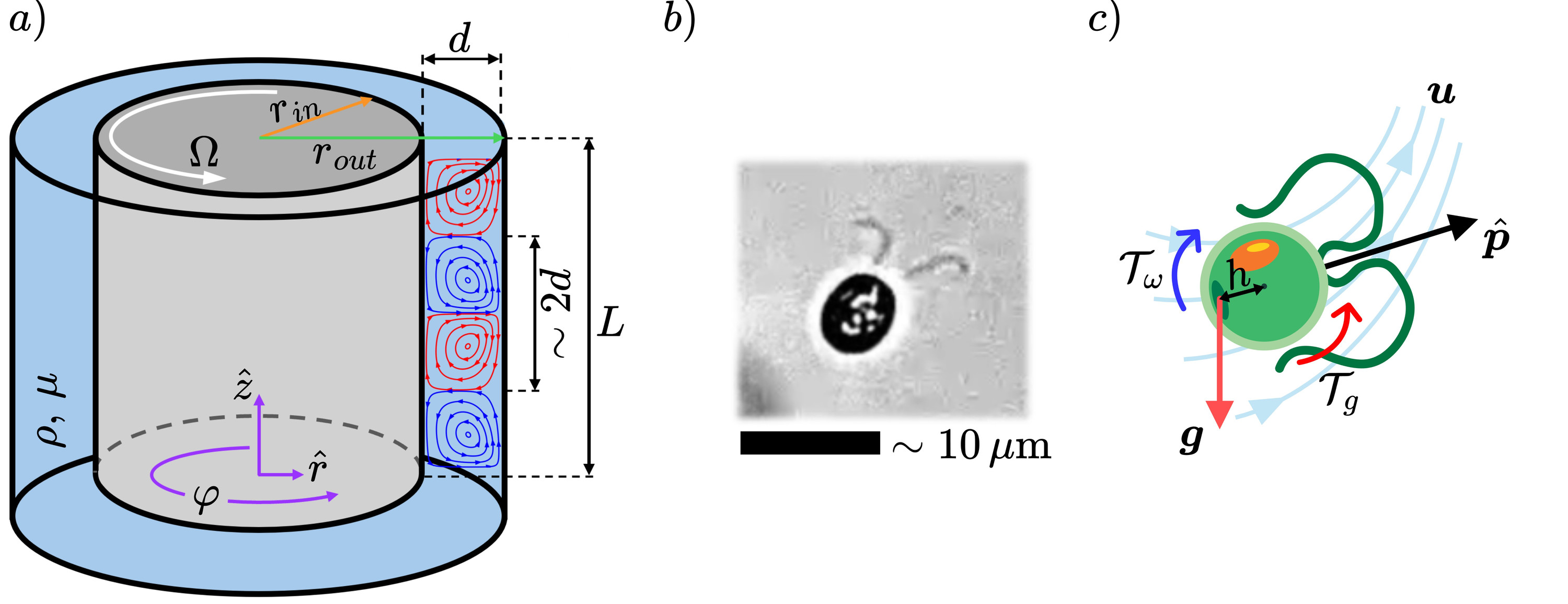}}
  \caption{a) Schematic of the Taylor-Couette employed in this work consisting of two concentric cylinders with radii $r_{in}$ and $r_{out}$, gap width $d$, annulus length $L$. The inner cylinder rotates at an angular velocity $\Omega$. Above the critical Reynolds number $\Rey_c$, steady axisymmetric Taylor vortices appear in the meridional plane $(r,z)$, here shown schematically. b) Brightfield image of the gyrotactic biflagellated microalgae \textit{C. reinhardtii}. c) Schematic depiction of a gyrotactic microalgae in a flow with a swimming direction $\boldsymbol{\hat{p}}$ governed by hydrodynamic and gravitational torques, $\mathcal{T}_{\omega}$ and $\mathcal{T}_{g}$, respectively. The latter is caused by the offset $h$ between the geometrical center and the center of mass. The orange spot on the body represents the light-sensitive eye-spot which enables phototaxis.}
\label{fgr:schematic}
\end{figure}

\begin{figure}
  \centerline{\includegraphics[width=13.5cm]{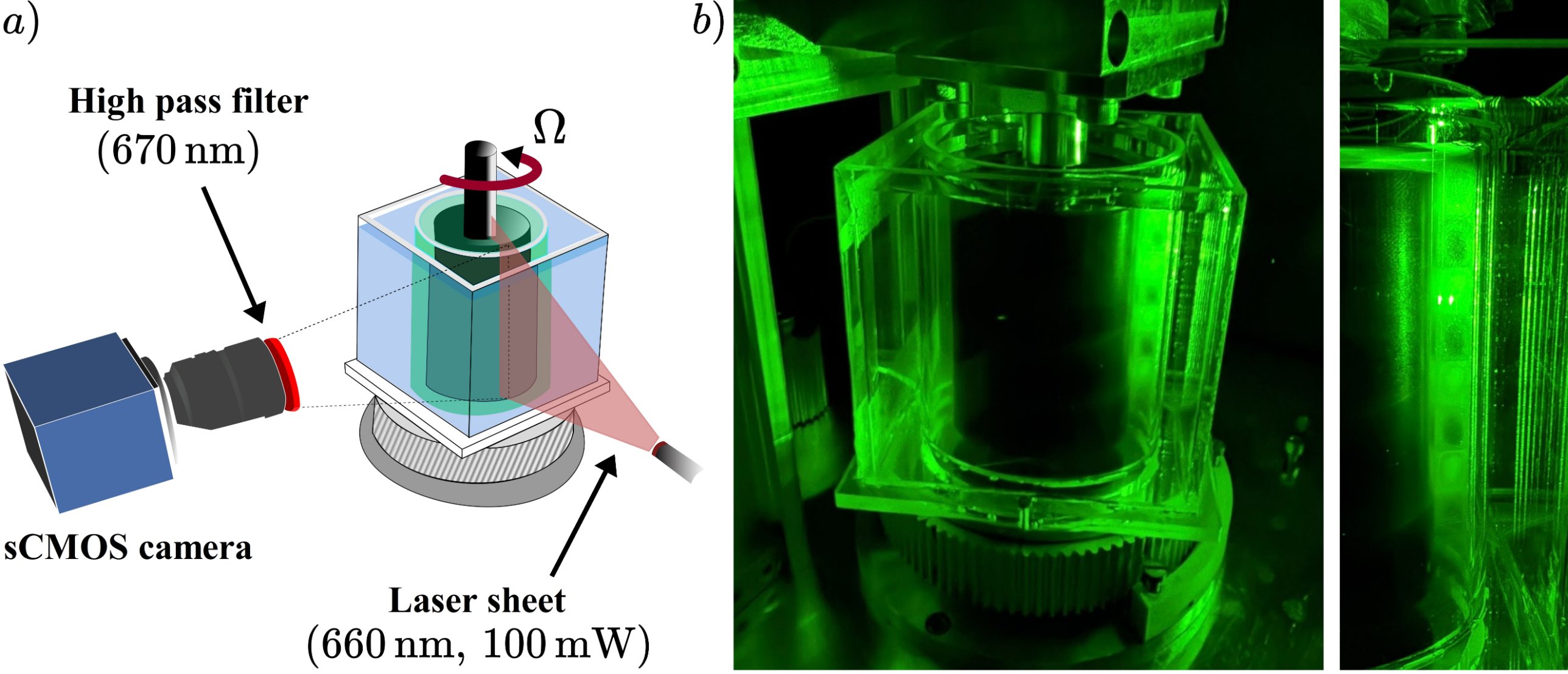}}
  \caption{a) Schematic depiction of the experimental set-up used in this work. A Taylor-Couette cell is used where the inner cylinder rotates with angular velocity $\Omega$. The gap between the two concentric cylinders is filled with a low density \textit{C. reinhardtii} suspension ($<0.1\,vol\%$). The outer cylinder is stationary. A box filled with water is placed around the outer cylinder to avoid any deformations due to the curved surface of the cylinder. A red laser sheet illuminates an axisymmetric plane of the flow to induced autofluorescence of the algal chlorophyll. A sCMOS camera is used to capture the fluorescent signal, which is isolated with a high pass filter. b) Photographs of the small gap TC system in operation ($d=1\,\mathrm{cm}$, $\Rey=388$) with microalgae, taken with a standard smartphone camera. A green laser sheet illuminates an axisymmetric meridional ($r,z$) plane of the flow; even without optical filters or image processing, the light scattered by the algae reveals a heterogeneous cell distribution that is clearly visible to the naked eye.} 
\label{fgr:experimentalsetup}
\end{figure}

We consider fluid flow in a Taylor-Couette (TC) system consisting of two concentric cylinders. The dynamics of an incompressible fluid are governed by the Navier-Stokes equations and the continuity equation:
\begin{equation}
    \rho \left( \partial_t \boldsymbol{u}+\left(\boldsymbol{u}\cdot\bnabla \right) \boldsymbol{u} \right) = -\bnabla p + \mu\bnabla^2\boldsymbol{u} 
    \label{eq:NS}
\end{equation}
\begin{equation}
    \bnabla \cdot \boldsymbol{u} =0
    \label{eq:continuity}
\end{equation}
where $\rho$ and $\mu$ are the density and the dynamic viscosity of the fluid, $\boldsymbol{u}$ and $p$ are the velocity and pressure fields. The Taylor-Couette geometry is characterized by inner and outer radii $r_{in}$, $r_{out}$, gap width $d=r_{out}-r_{in}$, radius ratio, $\eta=r_{in}/r_{out}$, and annulus length $L$, see Figure \ref{fgr:schematic}a. We only consider rotation of the inner cylinder, with an angular velocity $\Omega$. At the inner cylinder wall, $u_{\varphi}=\Omega r_{in}$ at $r=r_{in}$ and at the outer cylinder wall $\boldsymbol{u}=0$ at $r=r_{out}$. \\
We consider a steady-state flow and non-dimensionalize equations \ref{eq:NS} and \ref{eq:continuity} with the characteristic length scale $d$, the characteristic velocity scale $\Omega r_{in}$, and the pressure scale $d/\mu \Omega r_{in}$:
\begin{equation}
   \Rey \, \tilde{\boldsymbol{u}}\cdot\tilde{\bnabla} \tilde{\boldsymbol{u}}  = -\tilde{\bnabla} \tilde{p} + \tilde{\bnabla}^2\tilde{\boldsymbol{u}}
    \label{eq:NS_nondim}
\end{equation}
\begin{equation}
    \tilde{\bnabla}\cdot \tilde{\boldsymbol{u}}  =0
    \label{eq:continuity_nondim}
\end{equation}
where the inner-cylinder Reynolds number emerges as the controlling parameter:
\begin{equation}
    \Rey=\frac{\rho \Omega r_{in} d}{\mu}
    \label{eq:reynolds}
\end{equation}
The Reynolds number describes the relative magnitude between nonlinear inertial- and linear viscous terms of the flow. At low $\Rey$, viscosity dominates centrifugal forces and the flow can be described by a purely azimuthal circular Couette flow. As $\Rey$ is increased beyond the critical Reynolds number $\Rey_c$, for instance by increasing the angular velocity of the inner cylinder $\Omega$, viscosity can no longer damp centrifugal forces and Couette flow gives way to Taylor Vortex Flow (TVF). TVF is characterized by a steady, axisymmetric axially periodic array of counter-rotating toroidal vortices, one rotating in the clockwise- (CW) and one in the counterclockwise (CCW) direction. Each vortex cell has an approximate width and height equal to the gap width $d$. In the meridional plane, the flow organizes into closed streamlines around each vortex core, see Figure \ref{fgr:schematic}a. As $\Rey$ is increased further, The TVF state persists until a secondary instability excites azimuthal traveling waves on the Taylor vortices known as Wavy Vortex Flow \citep{grossmann2016high}. \\
Instabilities in Taylor-Couette flow are classically characterized by the Taylor number, $Ta$, which for inner rotation only is defined as $Ta=\Rey^2\,(1-\eta)/\eta$. Because we remain within the TVF regime in this work, we use $\Rey$ as the control parameter. The critical Reynolds number $\Rey_c$ characterizing the onset of TVF depends on the radius ratio $\eta$ as well as the length of the annulus $L$ and can be determined numerically and through linear stability analysis \citep{esser1996analytic,fasel1984numerical,razzak2019numerical,cole1976taylor}.
 \\
The TC system employed in this work is shown in Figure \ref{fgr:experimentalsetup}. Figure \ref{fgr:experimentalsetup}a shows a schematic representation, Figure \ref{fgr:experimentalsetup}b shows a photo of the active system with algae inside. An axisymmetric plane of the flow domain is illuminated with a green laser sheet. The light scattered by the algae reveals the emergence of a patterned distribution, observable by the naked eye. We will return to this observation later. The concentric cylinders are fitted onto a system which can rotate the two cylinders independently. Throughout this work, however, the outer cylinder is stationary and only the inner cylinder rotates at some angular velocity $\Omega$. Fixation of the outer cylinder allows us to enclose it with a rectangular box willed with water. The optical system (camera and laser sheet) used in the measurements can be positioned perpendicular with respect to the box to cancel any optical distortion otherwise produced by the curved surface of the cylinder.\\
The outer cylinder and the rectangular box are made out of Poly(methyl methacrylate). The inner cylinders are made out of anodized aluminum. The outer cylinder has a height of $12.2\,\mathrm{cm}$ and a radius of $4.7\,\mathrm{cm}$. Two inner cylinders are used throughout this work: A \textit{small gap} configuration ($d=1$ cm) and a \textit{large gap} configuration ($d=2$ cm). The dimensions of the two configurations are provided in Table \ref{tab:TC}. The transition from Couette flow to TVF at some critical $\Rey_c$ can be determined analytically and are provided in the table \citep{esser1996analytic}. Note that end-effects are neglected in the derivation for the instability criterion, which is especially relevant for the $d=2\,\mathrm{cm}$ system of which the gap width is only $0.2$ times the annulus length ($L=10\,\mathrm{cm}$) \citep{cole1974taylor,cole1976taylor}. As such, the actually onset may deviate from the analytical criterion. Throughout this work, we work well above the corresponding critical angular speed $\Omega_c=\mu\Rey_c/\rho r_{in}d$ to ensure a steady flow. The second hydrodynamic instability giving rise to Wavy Vortex Flow depends on the geometry of the system such as annulus length \citep{jones1985transition,razzak2019numerical}. Throughout the experiments, we operate at angular speeds at which we do not observe any wavy vortices to ensure axisymmetry of the vortex structures.
\begin{table}
\centering
\small
\begin{tabular}{c c c c c c}
\toprule
~ TC system~& ~ $d$ (cm) ~ & ~ $r_\mathrm{in}$ (cm)~  &~  $\eta = r_\mathrm{in}/r_\mathrm{out}$~  & ~ $Re_c$ ~ &~  $\Omega_c$ (rad\,s$^{-1}$)~  \\
\midrule
small gap & 1 & 3.7  & 0.79 & 93.3 & 0.252 \\
large gap & 2 & 2.7  & 0.57 & 72.3 & 0.134 \\
\bottomrule
\end{tabular}
\caption{Geometry and critical parameters of the two Taylor-Couette systems. Both share the same outer cylinder ($r_{out}=4.7\,\mathrm{cm}$), so the radius ratio $\eta$ is set by the inner cylinder radius. The critical Reynolds number marks the theoretical onset of Taylor vortex flow, neglecting end effects \citep{esser1996analytic}. The annulus length of both inner cylinders is $L=10\,\mathrm{cm}$. The corresponding critical angular velocity $\Omega_c$ is evaluated for water with $\mu = 1\,\mathrm{mPa\,s},\,\rho=1000\,\mathrm{kg\,m^{-3}}$.}
\label{tab:TC}
\end{table}

\

\subsection{Flow field characterization}
\label{subsec:flowfieldcharacterization}

\subsubsection{Optics and particle image velocimetry}
The optical set-up used throughout this work is sketched in Figure~\ref{fgr:experimentalsetup}a. A vertical light sheet illuminating a meridional plane of the TC cell is produced by a diode laser module (Coherent StingRay) with a wavelength of $660$~nm, $100$~mW nominal which incorporates a line generator optic (L01-30) delivering a flat-top line profile with a $30^{\circ}$ fan angle. The output is controlled through the analogue modulation input, driven by a function generator (Keysight 33210A) delivering a $5$~V square wave at $1$~kHz with a duty cycle between $60\,\%$ and $80\,\%$. Images are recorded at $90^{\circ}$ to the light sheet by a sCMOS camera fitted with a $105$~mm macro lens (Nikon AF Micro-Nikkor $f/2.8$D). Both the camera and the laser head are mounted on translation rails, so that the measurement plane and the field of view can easily be changed.\\
To verify the existence of Taylor vortices in our experiments, the flow fields are obtained by Particle Image Velocimetry (PIV). Image pairs are processed with the LaVision DaVis software using cross-correlation; because the flow is assumed steady, correlations are averaged over the whole image sequence to improve the signal-to-noise ratio. The resulting flow fields clearly show the existence of Taylor vortices (See Figure \ref{fgr:PIV-sim}), which are in good quantitative agreement with flow simulations, as we will discuss in \S~\ref{subsubsec:CFD}. 
No additional seeding is required for these measurements: the algae themselves act as PIV particles, so the same experiments used to determine the spatial distribution of microlalgae (described in \S~\ref{subsec:opticalmeasurements}) also yield the underlying flow field. We note that motile algae are not passive tracers; however, their swimming speed ($V_s \sim O(10-100)\,\upmu$m\,s$^{-1}$) is small compared to the typical vortex velocity ($U \sim O(10)\,\mathrm{mm\,s^{-1}}$), so advection dominates and any motility-induced bias is small. Control experiments with $11\,\mu\mathrm{m}$ polyamide tracer particles yield flow fields in agreement with those obtained with algae.

\subsubsection{Flow field simulations and comparisons to experiments}
\label{subsubsec:CFD}
\begin{figure}
  \centerline{\includegraphics[width=13.5cm]{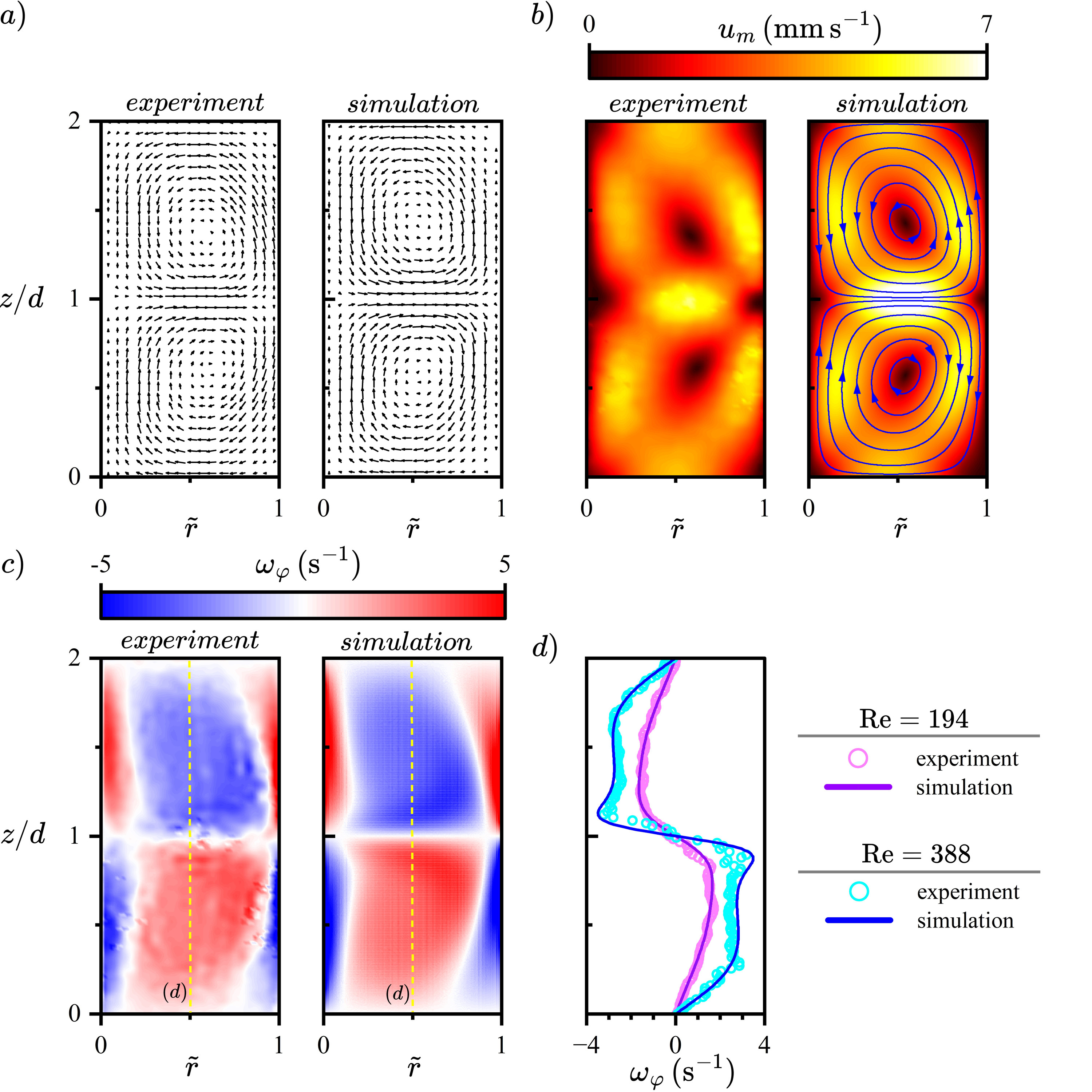}}
  \caption{Comparison of velocity fields obtained with PIV measurements and numerically resolved velocity fields for a vortex pair. a) Quiver plots of the velocity field in the meridional plane ($r,z$) for the experimentally- (left) and simulated fields (right) at $\Rey=388$ for the small gap TC system. b) Heatmap of the meridional velocity magnitude for the same flow same case as (a). For the simulated field, streamlines are overlaid. c) Heatmaps of the azimuthal vorticity component ($\omega_{\varphi}=\partial_z u_r-\partial_r u_z$) obtained with PIV measurements (left) and simulations (right) for $\Rey=388$. d) Azimuthal vorticity distributions along a vertical line positioned at $\tilde{r}=(r-r_{in})/(r_{out}-r_{in})=0.5$ (denoted by dashed lines in (c)) for $\Rey=194$ and $\Rey=388$ for the small gap TC system.}
\label{fgr:PIV-sim}
\end{figure}

The flow between two concentric cylinders in the Taylor-Couette system is resolved using the finite-element package \textit{Comsol Multiphysics}. The incompressible Navier-Stokes equations (Equation \ref{eq:NS}) in 2D axisymmetric formulation on the meridional domain are solved ($\partial_{\varphi}=0$). All three velocity components ($u_r,\,u_{\varphi},\,u_z$) are resolved for one vortex pair; $r_{in} \leq r\leq r_{out}$ and $0\leq z\leq 2d$, see Figure \ref{fgr:schematic}b. No-slip conditions are imposed on the inner cylinder, $u_\varphi|_{r=r_{in}}=\Omega r_{in}$, and the outer cylinder,  $u_\varphi|_{r=r_{out}}=0$. Periodic boundary conditions are imposed on the axial boundaries; $\boldsymbol{u}|_{z=0}=\boldsymbol{u}|_{z=2d},\,p|_{z=0}=p|_{z=2d}$ which means that we are essentially simulating a TC system with infinite length. A pressure point constraint is enforced arbitrarily in the lower-right corner of the rectangular domain; $p(r_{out},0)=1\,\mathrm{atm}$.\\
The simulated velocity fields are validated against velocity- and vorticity fields obtained with PIV, described in \S~\ref{subsec:opticalmeasurements}. In Figure \ref{fgr:PIV-sim}a, we plot the optically measured- and simulated velocity vector field for the small gap TC operated at $\Rey=388$. The $z$ axis is scaled with the cylinder gap $d=r_{out}-r_{in}$ such that the vertical axis spans between $z/d=0$ and $z/d=2$. The $r$ axis is scaled using $\tilde{r}=(r-r_{in})/(r_{out}-r_{in})$ such that the radial axis spans between $\tilde{r}=0$ and $\tilde{r}=1$. In Figure \ref{fgr:PIV-sim}b, the magnitude of the velocity vector field for the same measurement is plotted.\\
The measured and simulated velocity components are in good qualitative agreement with each other; both recover the mirrored structure of steady Taylor vortices characterized by inward radial jets at $z/d=0$ and $z/d=2$ and an outward radial jet at $z/d=1$ (See Figure \ref{fgr:PIV-sim}a and b). The maxima of the magnitude of the velocity field appears to be underestimated by the experiments (See Figure \ref{fgr:PIV-sim}b). In Figure \ref{fgr:PIV-sim}c we compare the azimuthal vorticity components, $\omega_{\varphi}=\partial_z u_r-\partial_r u_z$, obtained through PIV and simulations. Both methods produce the same characteristic distribution. In Figure \ref{fgr:PIV-sim}d, the azimuthal vorticity distribution is plotted along a vertical line ($\tilde{r}=0.5$) depicted by the dashed line in \ref{fgr:PIV-sim}c for two flow cases ($\Rey=194$ and $\Rey=388$ for the small gap TC system). The vorticity distribution shows quantitative agreement for both flow states.

\subsection{Microalgae cultivation and suspension preparation}
In this study, we investigate the motile microalgae \textit{C.~reinhardtii}, depicted in Figure \ref{fgr:schematic}b and schematically in Figure \ref{fgr:schematic}c. \textit{C.~reinhardtii} is a unicellular micron-sized green algae widely used as a model organism, in particular to study flagellar beating and genetics, but also phototaxis and the collective motion of puller-type swimmers in flow \citep{goldstein2015green}. Wild-type CC-125 cells are used throughout this study. As schematically depicted in Figure~\ref{fgr:schematic}c, \textit{C.~reinhardtii} is biflagellated and swims with a breaststroke-like beating pattern, at speeds $V_s \sim O(10-100)\,\upmu$m\,s$^{-1}$ \citep{goldstein2015green}. \textit{C.~reinhardtii} is gyrotactic, most probably because of a bottom-heavy mass distribution, i.e. an offset between its centre of mass and its centre of buoyancy (see Figure~\ref{fgr:schematic}c).\\
Cells are cultured in Tris-Acetate-Phosphate (TAP) medium under a 14/10~h light/dark cycle at $26\,^{\circ}\mathrm{C}$. Cultures were inoculated from a CC-125 agar slant typically grown for four days, in the exponential growth phase. The working suspension was prepared by diluting a small volume of culture in fresh TAP medium, yielding a very dilute suspension ($< 0.1\,\mathrm{vol}\%$) with a cell concentration of the order of $10^{4}\,\mathrm{cells\,ml^{-1}}$. At this dilution, no bioconvection occurs and steric and hydrodynamic cell-cell interactions are negligible.

\subsection{Obtaining the spatial distribution of microalgae}
\label{subsec:opticalmeasurements}

The spatial distribution of the algae is obtained from Laser Induced Fluorescence (LIF) of the chlorophyll of the algae cells, where the auto-fluorescencent peak of \textit{C.~reinhardtii} is slightly above $680$ nm \citep{ueno2019adaptation} and collected through a $670$ nm long-pass filter that rejects the excitation light and any residual scattering (Figure~\ref{fgr:experimentalsetup}a). Photosynthetic micro-algae are generally insensitive to red light \citep{harris2001chlamydomonas, javadi2020photo}, a property commonly exploited to visualise algae at the single-cell scale or in two-dimensional flows by direct illumination \citep{guasto2012fluid, durham2009disruption, durham2013turbulence}. \cite{drescher2010direct} demonstrated the autofluorescence of \textit{C.~reinhardtii} under $635$~nm excitation at the single-cell level, showing that fluorescence imaging can be performed without triggering a phototactic response. Measured intensity fields are taken as a proxy for the local cell concentration. 
\\
The dilute suspensions is initially kept in the dark for $15$--$30$~min without flow, so that the cells recover an orientation distribution unbiased by light of their growth conditions. The suspension is then transferred to the TC system operated above $\Rey_c$. Accumulation patterns typically become visible after several minutes, however, to be sure that the spatial distribution no longer evolve in time, LIF measurements are started after a waiting time of $40$~min. Intensity measurements are taken for several rotations of the inner cylinders at a frame rate of $20$ fps. The individual frames are subsequently averaged and binned into an effective probability heat map $\mathcal{P}(r,z)$ with square bins with sides of $d/100$. $\mathcal{P}(r,z)$ is scaled between zero and one such that zero corresponds to the lowest average intensity and one corresponds to the largest average intensity. 

\section{Ring accumulation of motile microalgae in Taylor vortices}
\label{sec:expresults}
Even without optical filters or image processing, scattered light alone reveals a heterogeneous accumulation pattern observable by eye (Figure~\ref{fgr:experimentalsetup}b). Laser induced fluorescence (\S~\ref{subsec:opticalmeasurements}) resolves this pattern in detail, showing how the motile algae are distributed within the meridional plane of the vortical flow. In Figure \ref{fgr:expresults}a, an instantaneous algae distribution is plotted for the small gap TC operated at  the exact same experimental conditions as used for the image shown in Figure~\ref{fgr:experimentalsetup}b ($\Rey=388$). {%a video of the recorded LIF data can be found \textbf{here}}. 
6 vortices are shown which have a periodic accumulation pattern: CCW rotating vortices have a lower algae population in the vortex core while CW rotating vortices appear to have a higher algae population in the core. For both vortices, the core appears to be surrounded by a region of higher algae density. By time-averaging the LIF time-series an effective spatial distribution probability map, $\mathcal{P}(r,z)$, can be obtained as shown in Figure~\ref{fgr:expresults}b. The spatial probability map corroborates the single-frame observation of Figure~\ref{fgr:expresults}a: In CCW vortices, microalgae largely avoid the vortex core, whereas in clockwise (CW) vortices microalgae tend to strongly prefer the vortex core. Moreover, the higher density surrounding the core appears to consist of sharp concentric ring-like structures. Radial probability distributions $\mathcal{P}(r)$ through the vortex cores are shown in  Figures~\ref{fgr:expresults}d and ~\ref{fgr:expresults}e. Figure~\ref{fgr:expresults}d shows the radial distribution through the CCW rotating vortex $(-)$ which shows that the depleted vortex cores are surrounded by two sharp accumulation rings. Conversely, Figure~\ref{fgr:expresults}e shows the radial distribution through the CW rotating vortex $(+)$ which indicates that two rings also surround the populated vortex cores. From the inset, it appears that the peaks of the accumulation rings do not appear at the same positions. Instead, they are complementary; the position at which peaks arise (denoted by continuous vertical lines) for one vortex appear at the position of valleys (denoted by dashed vertical lines) for its counterpart, and vice versa: The accumulation patterns of microalgae in vortices are complementary.\\
The exact same experiment is performed with microalgae that been immotilized by addition of iodine rendering them passive. In Figure~\ref{fgr:expresults}c, an instantaneous LIF frame is provided showing no apparent heterogeneity: The passive particles do not deplete certain regions of the flow or form any patterns, which proves that the observed heterogeneity is a motility induced phenomenon. 
\begin{figure}
  \centerline{\includegraphics[width=13.5cm]{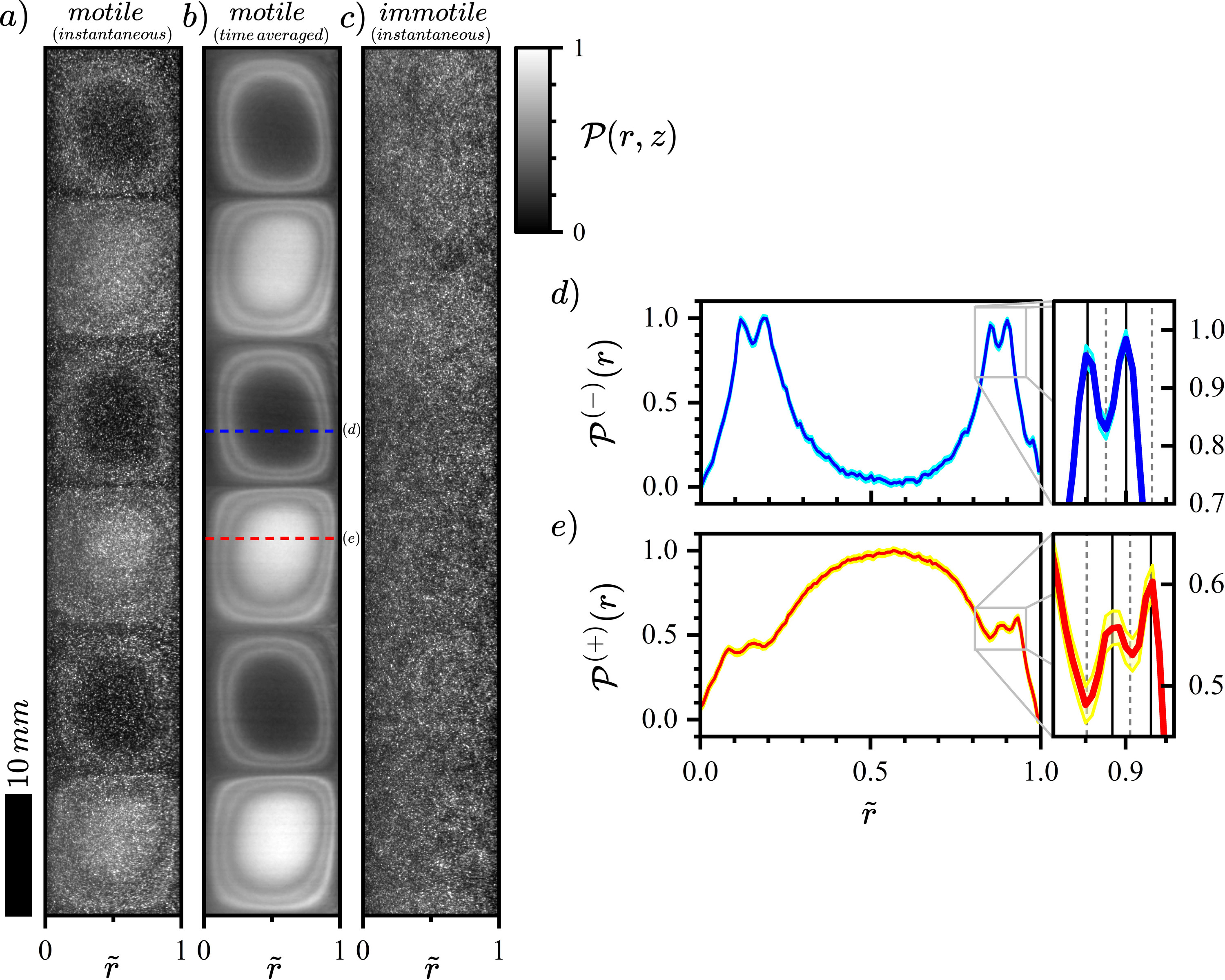}}
  \caption{Experimentally obtained spatial distributions of the microalgae \textit{C.~reinhardtii} in TVF for the small gap TC configuration ($d=1\,\mathrm{cm}$) operated at $\Omega=1.05$ rad\,s$^{-1}$ corresponding to $\Rey=388$. a) Single LIF recorded frame showing the instantaneous position of microalgae in the meridional plane. White pixels indicate the position of a microalgae. Black indicates absence of algae. b) Time-averaged heatmap of the LIF recording yielding the effective spatial distribution probability map, $\mathcal{P}(r,z)$, normalized such that $0$ corresponds to the lowest averaged intensity and $1$ corresponds to the largest avearged intensity.  Two color-coded vertical dashed lines running through two vortices indicate the axial position of the radial distribution profiles shown in (d) and (e). c) Single LIF recorded frame showing the instantaneous position of immotile \textit{C.~reinhardtii} in the meridional plane. Algae have been rendered passive by addition of iodone. d) Normalized radial distribution of microalgae through a CCW rotating vortex, $\mathcal{P}^{(-)}(r)$. Cyan line indicates the standard error of the time-averaging. e) Normalized radial distribution of microalgae through a CW rotating vortex, $\mathcal{P}^{(+)}(r)$. Yellow line indicates the standard error of the time-averaging.} 
\label{fgr:expresults}
\end{figure}
\begin{figure}
  \centerline{\includegraphics[width=13.5cm]{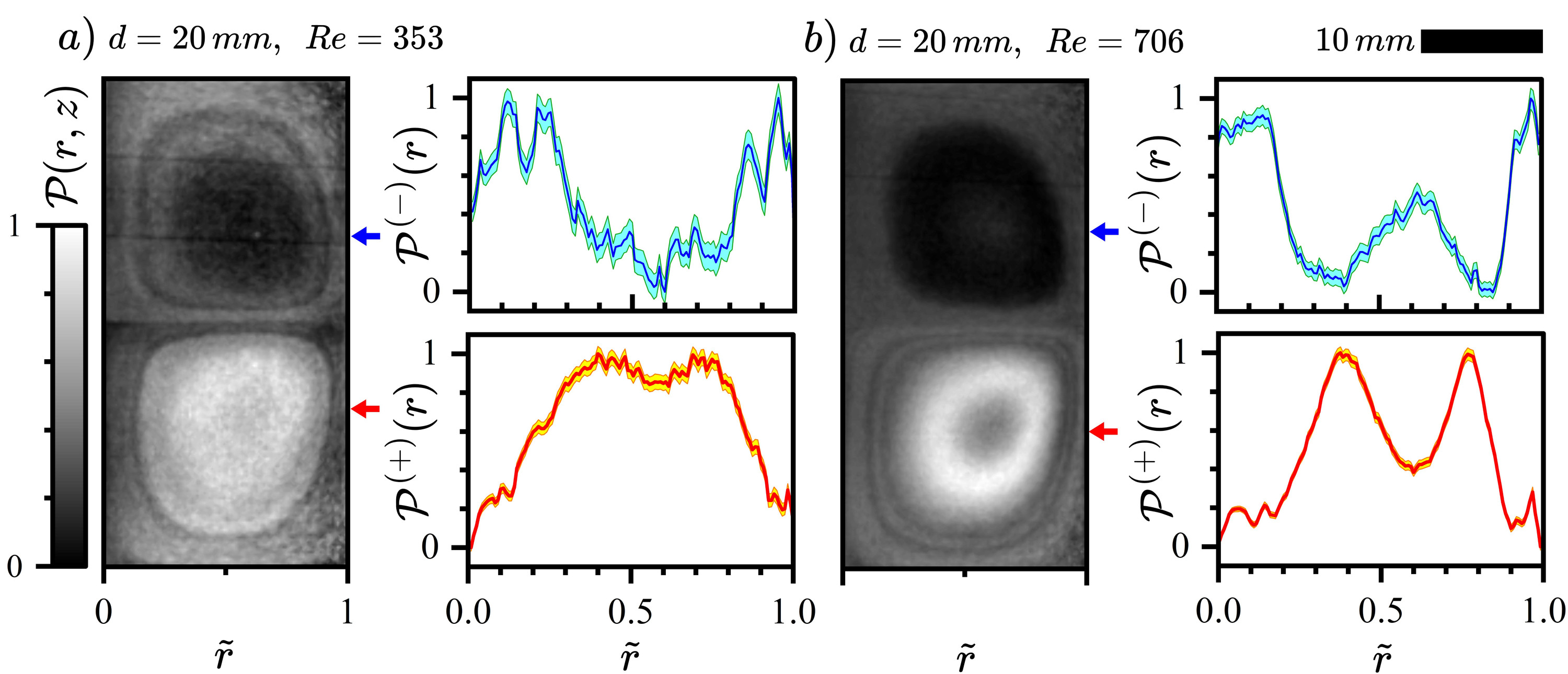}}
  \caption{Experimentally obtained spatial distributions of \textit{C.~reinhardtii} in vortices generated in the large gap TC configuration ($d=2\,\mathrm{cm}$) for two $\Rey$ cases. The greyscale heat maps indicate the time-averaged spatial map within TVF flow, $\mathcal{P}(r,z)$. White indicates a locally high algae concentration. Black indicates absence of algae. The line graphs represent the intensity over a line, indicated with arrows in the corresponding $\mathcal{P}(r,z)$ maps. the superscripts $(-)$ and $(+)$ correspond to the CCW- and CW rotating vortices, respectively. 
  The standard error of the time-averages are shown in the the radial distribution profiles. Note that in both the distribution maps as well as the line distribution profiles, the time-averaged distribution is normalized such that $\mathcal{P}(r,z)=0$ corresponds to the lowest measured intensity and $\mathcal{P}(r,z)=1$ corresponds to the largest measured intensity. a) Spatial distribution of motile algae in a vortex pair for $d=2\,\mathrm{cm}$ $\Omega=0.654$ rad\,s$^{-1}$ $\Rey=353$. b) Spatial distribution of motile algae in a vortex pair for $d=2\,\mathrm{cm}$ $\Omega=1.31$ rad\,s$^{-1}$ $\Rey=706$.} 
\label{fgr:expresults2cm}
\end{figure}
\\ 
We now move to the large gap TC system ($d=2\,\mathrm{cm}$). Throughout the experiments with this configuration, $5$ vortices appear since $L/d=5$. Figure~\ref{fgr:expresults2cm} shows the time-averaged distribution maps of a representative vortex pair for two flow conditions. Figure~\ref{fgr:expresults2cm}a shows the spatial distribution, $\mathcal{P}(r,z)$, for operation at $\Omega=0.654$ rad\,s$^{-1}$ corresponding to $\Rey=353$. Radial profiles $\mathcal{P}^{(\pm)}(r)$ through the vortex centers are shown adjacent to the spatial distribution map. The axial position at which the radial profiles are taken are indicated by color-coded arrows. In the CCW rotating vortex (upper vortex) we observe that the vortex core is largely depleted of microalgae. Similar to the patterns observed for the small gap configuration in Figure~ \ref{fgr:expresults}b, the depleted vortex core is surrounded by two rings and the CW rotating vortex core is nearly completely populated with algea, with a slight depression in the vortex center as can be seen from $\mathcal{P}^{(+)}(r)$. Again, the accumulation patterns appear to invert between the CWW and the CW rotating vortices. \\
Compared to the small gap TC system (Figure \ref{fgr:expresults}b), the time-averaged spatial distribution is less well-defined; A smaller number of rings appear and the rings that do emerge are broader. For a similar Reynolds number, the flow in the small gap TC has larger speeds in the meridional plane ($\Rey=388$, $u_{m,max}\approx0.8\,\mathrm{cm\,s^{-1}}$) compared to the large gap TC system ($\Rey=353$, $u_{m,max}\approx0.5\,\mathrm{cm\,s^{-1}}$). Because of the smaller contribution of advection to the motion of the algae for lower meridional speeds, the swimming contribution becomes more dominant allowing cells to swim larger distances per length advected broadening any accumulation structures. Similarly, the vorticity magnitude also notably differs: The small gap TC system at $\Rey=388$ has a substantially larger out-of-plane shear rate ($\Omega r_{in}/d\approx3.8\,\mathrm{s^{-1}}$) compared to the large gap TC ($\Omega r_{in}/d\approx0.9\,\mathrm{s^{-1}}$) for $\Rey=353$. Therefore, for the large gap TC, the contribution of vorticity on the gyrotactic dynamics of the cells is relatively minor compared to gravitactic re-alignment and rotational noise. Rotational noise randomly reorients the cells, so that they may sample larger regions of the flow rather than remaining confined to any deterministic attracting structures that would sharply concentrate them. This broadens accumulation patterns and may explain the relatively broad peaks in Figure \ref{fgr:expresults2cm}a compared to \ref{fgr:expresults}b. \\
In Figure \ref{fgr:expresults}d, the spatial distribution of microalgea in the large gap TC configuration is shown for $\Rey=706$. Consequently, the out-of-plane shear rate has doubled ($\Omega r_{in}/d\approx1.8\,\mathrm{s^{-1}}$) and the maximum speed in the meridional plane has increased to $u_{m,max}\approx1.1\,\mathrm{cm\,s^{-1}}$. Therefore, both the potential cross-stream drift per advected length and the contribution of rotational noise on particle orientation have approximately halved. The resulting accumulation pattern is notably more smooth and the accumulation/depletion ring structures appear to have a finer structure. Moreover, the nature of the pattern has changed significantly compared to \ref{fgr:expresults}a: The CCW rotating vortex (upper vortex) vortex core is now populated. In the CW rotating vortex (lower vortex), a broad ring has formed with a depletion zone around the center of the vortex. The relatively thick ring-like structure is bordered by a thin ring structure and the patterns in the vortex pair still appear as near mirror images of each other.\\
While for the large gap TC system we observe qualitatively different accumulation patterns within the stable $\Rey$ range of TVF (Figures~\ref{fgr:expresults2cm}a and \ref{fgr:expresults2cm}b). Within the stable $\Rey$ range for the small gap TC system, the accumulation patterns observed are nearly identical, hence we only show $\Rey=388$ (Figure~\ref{fgr:expresults}). 

\section{Stochastic simulations of microalgae in Taylor vortices}
\label{sec:stochsim}
We now turn to stochastic simulation of the system to investigate the physical origin of the distribution patterns observed in the experimental results.\\
\textit{C.~reinhardtii} has a characteristic response time of $\tau_{cell}=(2/9)(\rho_{cell} d_{cell}^2)/\mu \sim\textit{O}(10^{-5})\,\mathrm{s}$. The response time of the flow is approximately $\tau_{flow}=(\rho d^2/\mu)Re^{-1}\sim \textit{O}(10^{-1}-10^{0})\,\mathrm{s}$. The ratio of the two time scales is the Stokes number $St$ and characterizes the response time of a suspended particle to the flow. For \textit{C.~reinhardtii} in TVF, $St\sim\textit{O}(10^{-4}-10^{-5})$ which means that cells respond nearly instantaneously to the flow. The microalgae displacement in a dilute suspension is therefore simply a superposition of the swimming speed $V_s$ in the swimming direction described by the unit vector $\hat{\boldsymbol{p}}$ onto the background flow $\boldsymbol{u}(\boldsymbol{x})$:
\begin{equation}
    \dot{\boldsymbol{x}}=\boldsymbol{u}(\boldsymbol{x})+V_s\hat{\boldsymbol{p}}
\end{equation}
This is corroborated by the observation that immotile algae do not form any heterogeneity in TVF, as demonstrated in Figure~\ref{fgr:expresults}c. In the Stokes' regime, the orientation $\hat{\boldsymbol{p}}$ of a spherical gyrotactic particle in a flow is governed by a balance between gravitational torque $\mathcal{T}_{g}$ due to the bottom-heaviness and vorticity induced torque $\mathcal{T}_{\omega}$. \citep{pedley1987orientation,pedley1992hydrodynamic}. A schematic representation of a gyrotactic microalgae is shown in Figure \ref{fgr:schematic}c. The temporal evolution of the swimming direction $\hat{\boldsymbol{p}}$ is described by:
\begin{equation}
        \boldsymbol{{\dot{\hat{p}}}}=\frac{1}{2B}\left[ \boldsymbol{{\hat{z}}} - \left( \boldsymbol{{\hat{z}}}\cdot{\boldsymbol{{\hat{p}}}} \right)\boldsymbol{{\hat{p}}} \right] + \frac{1}{2}\boldsymbol{\omega}\times \boldsymbol{{\hat{p}}} + \mathfrak{D}_r
        \label{eq:pedley}
\end{equation}
The gravitactic reorientation timescale $B$ corresponds to the reorientation of  $\boldsymbol{{\hat{p}}}$ with the vertical direction ${\boldsymbol{\hat{z}}}$ in the absence of flow governed by the balance of the gravitational torque and the viscous torque such that $B =  \mu \varsigma/ 2g\rho_{cell} h$, where $\mu$ is the viscosity of the surrounding medium, $\varsigma$ is the dimensionless resistance coefficient for rotation about an axis perpendicular to $\boldsymbol{{\hat{p}}}$, $g$ is the gravitational acceleration, $\rho_{cell}$ is the mean density of the SPP and $h$ is the distance between the center of mass and the geometrical center \citep{guasto2012fluid, pedley1990new}. $\boldsymbol{\omega}$ is the local vorticity defined as the curl of the fluid velocity, $\boldsymbol{\omega}={\bnabla}\times \boldsymbol{u}$. $\mathfrak{D}_r$ reflects any rotational noise such as a temporary out-of-phase swimming gait. Note that for non-spherical cells, the flow induced rotations are modulated by the strain-rate tensor $\mathsfbi{E}$. As the microalgae in our experiments are nearly spherical, this term is negligible.\\
Because of the inherent noisiness of the motility of \textit{C.~reinhardtii} \citep{goldstein2009noise}, we turn to a stochastic formulation of equation \ref{eq:pedley}. The temporal evolution of the swimming direction $\boldsymbol{{\hat{p}}}=(p_r,\,p_{\varphi},\,p_z)$ is expressed as:
\begin{equation}
        d\boldsymbol{{{\hat{p}}}}=\left[ \frac{1}{2B}\left[ \boldsymbol{{\hat{z}}} - \left( \boldsymbol{{\hat{z}}}\cdot{\boldsymbol{{\hat{p}}}} \right)\boldsymbol{{\hat{p}}} \right] + \frac{1}{2}\boldsymbol{\omega}\times \boldsymbol{{\hat{p}}}\right]dt+\sqrt{2\mathcal{D}_r}\boldsymbol{{\hat{p}}}\times dW
        \label{eq:SDE}
\end{equation}
Where the term between brackets corresponds to the deterministic gyrotactic dynamics, the additional term represents rotational diffusion enforced through a Wiener process with $d\boldsymbol{W}=(dW_r,\,dW_{\varphi},\,dW_z)$ where $dW_i=\sqrt{dt}\,\xi $. $\xi$ has zero mean and unity variance. $\mathcal{D}_r$ is the rotational diffusion constant in $\mathrm{rad^2\,s^{-1}}$. For each vector component of a microalgae in the meridional plane of TVF flow the temporal evolution follows from:
\begin{equation}
dp_r = \left[\frac{1}{2B}\left(-p_z p_r\right)
  + \frac{1}{2}\left(\omega_\varphi p_z - \omega_z p_\varphi\right)
  + \dot{\varphi}\,p_\varphi\right]dt
  + \sqrt{2\mathcal{D}_r}\left(p_\varphi\,dW_z - p_z\,dW_\varphi\right)
\end{equation}
\begin{equation}
dp_\varphi = \left[\frac{1}{2B}\left(-p_z p_\varphi\right)
  + \frac{1}{2}\left(\omega_z p_r - \omega_r p_z\right)
  - \dot{\varphi}\,p_r\right]dt
  + \sqrt{2\mathcal{D}_r}\left(p_z\,dW_r - p_r\,dW_z\right)
\end{equation}
\begin{equation}
dp_z = \left[\frac{1}{2B}\left(1 - p_z^{2}\right)
  + \frac{1}{2}\left(\omega_r p_\varphi - \omega_\varphi p_r\right)\right]dt
  + \sqrt{2\mathcal{D}_r}\left(p_r\,dW_\varphi - p_\varphi\,dW_r\right)
\end{equation}
\noindent where $\dot{\varphi} = (u_\varphi + V_s p_\varphi)/r$ is the rotation
rate of the local cylindrical basis of a cell.\\
Because TVF is axisymmetric, the spatial distribution of microalgae in the flow is assumed to be axisymmetric as well. Accordingly, the position of a microalgae is only evolved in the meridional $(r,z)$ plane:
\begin{equation}
        dr=\left[u_r(r,z)+V_sp_r \right]dt;~~~~~~~~~~dz=\left[u_z(r,z)+V_sp_z \right]dt
        \label{eq:SDE_dsplace}
\end{equation}
Note that \textit{C.~reinhardtii} do not exhibit Brownian motion, hence the displacement is purely deterministic where noise enters through orientational fluctuations in our model.\\
At the axial boundaries we apply periodic boundary conditions to the particle positions, which corresponds to an infinitely long cylinder which neglects end-effects. Interactions of \textit{C.~reinhardtii} and surfaces are complex \citep{buchner2021hopping}. To avoid introducing nonphysical surface interactions, we impose no boundary conditions at the radial walls; instead, particles that reach them are removed from the simulation. In practice, this removes only a few percent of the particles. Because we initialize a large number of particles in our simulations ($\geq10^5$), this has negligible effect on the ensemble statistics.
\\
In the numerical implementation, a split-step method is utilised: The deterministic orientation and position are advanced with a classical RK4 method followed by an Euler-Maruyama update of the stochastic term. The unit length of $|\hat{\boldsymbol{p}}|$ is enforced by renormalization of $\hat{\boldsymbol{p}}$ at each timestep. The  velocity- ($u_r,u_{\varphi},u_z$) and vorticity ($\omega_r,\,\omega_{\varphi},\,\omega_z$) components are interpolated from the simulated flow fields described in \S~\ref{subsubsec:CFD}. $n=200.000$ particles are initialized homogeneously over the vortex pair $r_{in} \leq r\leq r_{out}$ and $0\leq z\leq 2d$. Each particle is assigned a random orientation on the unit sphere. The system is integrated for $t=0-600\,\mathrm{s}$ with timesteps of $\Delta t=0.005\,\mathrm{s}$. After this transience, a time-averaged density field $\mathcal{P}(r,z)$ is constructed similarly to how the LIF data is treated: We bin the particle positions for $200$ separate frames separated by $0.2\,\mathrm{s}$, essentially time-averaging over $40\,\mathrm{s}$. The obtained distribution field is scaled between zero and one such that zero corresponds to the bin with the smallest number of particles, and one corresponds to the bin width the largest number of particles. For the comparison to the experimentally obtained time-average distribution maps, square bins are used with sides of $d/100$. \\
Motility characteristics are adopted from literature and measurements in our lab; the gravitactic timescale is taken as $B=6\,\mathrm{s}$, swimming speed as $V_s=75\pm25\,\mu\mathrm{m\,s^{-1}}$, and rotational diffusion coefficient as $\mathcal{D}_r=0.1\,\mathrm{rad^2\,s^{-1}}$ \citep{barry2015shear,kamykowski1992comparison,hwang2014stability,liu2020swimming,mehmood2025three,polin2009chlamydomonas,drescher2010direct}.\\
\begin{figure}
  \centerline{\includegraphics[width=13.5cm]{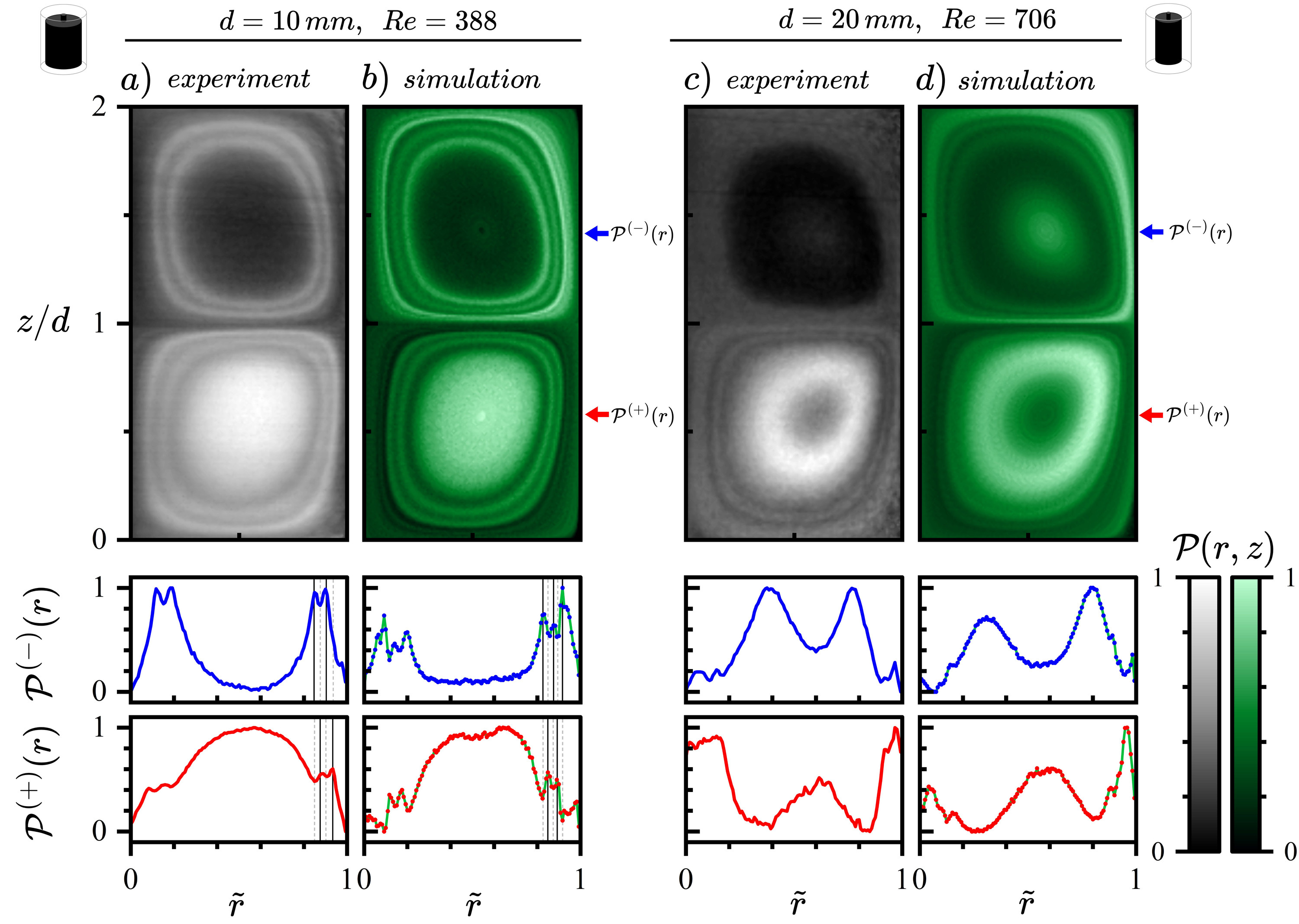}}
  \caption{Comparison between experimental- and simulated spatial distribution of microalgae in a vortex pair. Stochastic simulations are performed with gravitactic timescale $B=6\,\mathrm{s}$, swimming speed $V_s=75\pm25\,\mu\mathrm{m\,s^{-1}}$, and rotational diffusion coefficient $\mathcal{D}_r=0.1\,\mathrm{rad^2\,s^{-1}}$.
  The heatmaps show the spatial distribution maps. A black-white color-map is used for the experimental results. A green color-map is used for the simulated results. Below the maps, the respective radial distribution profiles through the vortices are shown. The axial position of the profiles are indicated by arrows. a) Spatial distribution of motile algae in a vortex pair for the small gap TC for $\Rey=388$. b) Spatial distribution of motile algae in a vortex pair for the large gap TC for $\Rey=706$. }
\label{fgr:simulation}
\end{figure} 

\subsection{Comparing simulations to experiments}
\label{subsec:comparison_sim}
In Figure \ref{fgr:simulation}, we compare the accumulation patterns obtained through stochastic simulations (green color-maps) of gyrotactic self-propelled particles to two experimental cases (black-white color-maps) discussed in \S~\ref{sec:expresults}. In Figure \ref{fgr:simulation}a, the experimental- and simulated spatial distributions maps $\mathcal{P}(r,z)$ of cells in a vortex pair are shown for the small gap TC for $\Rey=388$. Normalized radial distribution functions $\mathcal{P}^{(\pm)}(r)$ at the axial height where the vortex centers are located are plotted below, indicated by the color-coded arrows. Qualitatively, the simulated and experimental $\mathcal{P}(r,z)$ maps are equivalent; particles deplete the vortex core of the CCW rotating vortex and populate the vortex core of the CW rotating vortex. The vortex cores are surrounded by ring-like structures and the distribution patterns for the CCW- and the CW vortex structures are inverted mirror images of each other. Some discrepancies can be identified: First, in the experiments the accumulation structures in the CW vortex cover a larger part of the flow domain: the rings appear wider than in the simulations. Second, in the CCW vortex, the simulated map predicts three concentric rings. In the experiments we observe only two. Lastly, from the radial distribution profiles it is noticeable that the relative intensity differs between the peripheral ring structures, as well as the vortex core patterns. Several effects may be responsible for the discrepancies. For instance, the dilute approximation may no longer hold in the highly populated areas of the flow inducing particle-particle interactions and/or bioconvective phenomena. Additionally, the motility parameters used in this work may not fully capture microalgae dynamics and biological variation found in algal populations; morphology effects \citep{barry2015shear}, non-gaussian swimming speed distributions \citep{mehmood2025three}, variations in the gravitactic timescale $B$ \citep{sengupta2017phytoplankton}, the helical motion of \textit{C.~reinhardtii} along its trajectories \citep{ruffer1985high} and so forth.\\
Figure~\ref{fgr:simulation}b compares the simulated and experimental spatial distributions over a vortex pair in the large-gap system for $\Rey = 706$. In the CCW rotating vortex, the simulation reproduces the accumulation around the vortex center. The simulation also produces faint ring structures around the vortex core which are not observed experimentally. In the CW rotating vortex, the broad ring structure and the thin ring structure surrounding it are both reproduced. As for the small-gap system (Figure~\ref{fgr:simulation}\textit{a}), the largest discrepancies appear in the magnitudes of the distribution peaks and in the accumulation near the cylinder walls. These may arise from cell-wall interactions not captured by the model, or from the other sources of discrepancy discussed above.\\
Stochastic simulations of self-propelled point particles thus reproduce both the ring-like accumulation and the pattern inversion for both experimentally investigated TC systems, supporting the validity of stochastic torque-balance models of gyrotactic swimming. In the following sections, we vary the model parameters systematically to identify the mechanisms behind the emergence of these patterns.

\subsection{Gravitational bias breaks the vortex-pair symmetry}
\label{subsec:grav_inversion}
One of the most striking features of the experimental results is complementary nature of the accumulation patterns. The Taylor vortices within a vortex pair are mirror images of each other across the axial plane separating them, yet the cell distributions they contain are inverted. Here, we use our validated stochastic model to investigate the effect of gravitational bias on pattern asymmetry. In Figure~\ref{fgr:simulation_grav}a and b, the experimental (a) and simulated (b) are again shown with gravity in the axial direction for the the small gap TC for $\Rey=388$. In Figure~\ref{fgr:simulation_grav}c, the gravitational direction is changed to be radially inward towards the inner-cylinder. I.e. in absence of flow microalgae would migrate radially outward towards $\tilde{r}=1$. With the direction of gravity aligned with the axis of symmetry inherent to the flow structures we obtain a perfectly symmetrical spatial distribution; both vortex cores are fully populated surrounded by two identical ring-like structures. In Figure~\ref{fgr:simulation_grav}d, gravity is oriented radially outward. This also produces a perfectly symmetrical distribution, however, now with the vortex cores depleted. In Figure~\ref{fgr:simulation_grav}e, axial distribution profiles, $\mathcal{P}(z)$, are plotted corresponding to the spatial maps in \ref{fgr:simulation_grav}c and \ref{fgr:simulation_grav}d. We observe that the two axial profiles now become complementary: accumulation for one case (Figure~\ref{fgr:simulation_grav}c) appears where depletion occurs for the inverted case (Figure~\ref{fgr:simulation_grav}d), and vice versa. \\
In the cavity-flow experiments of \citet{durham2013turbulence}, the plane of symmetry between the two counter-rotating vortices was by construction aligned with the direction of gravity. Consistent with our findings, this produced symmetric accumulation patterns whereby the gyrotactic alga \textit{Heterosigma akashiwo} populated the cores of both vortices.
\begin{figure}
  \centerline{\includegraphics[width=13.5cm]{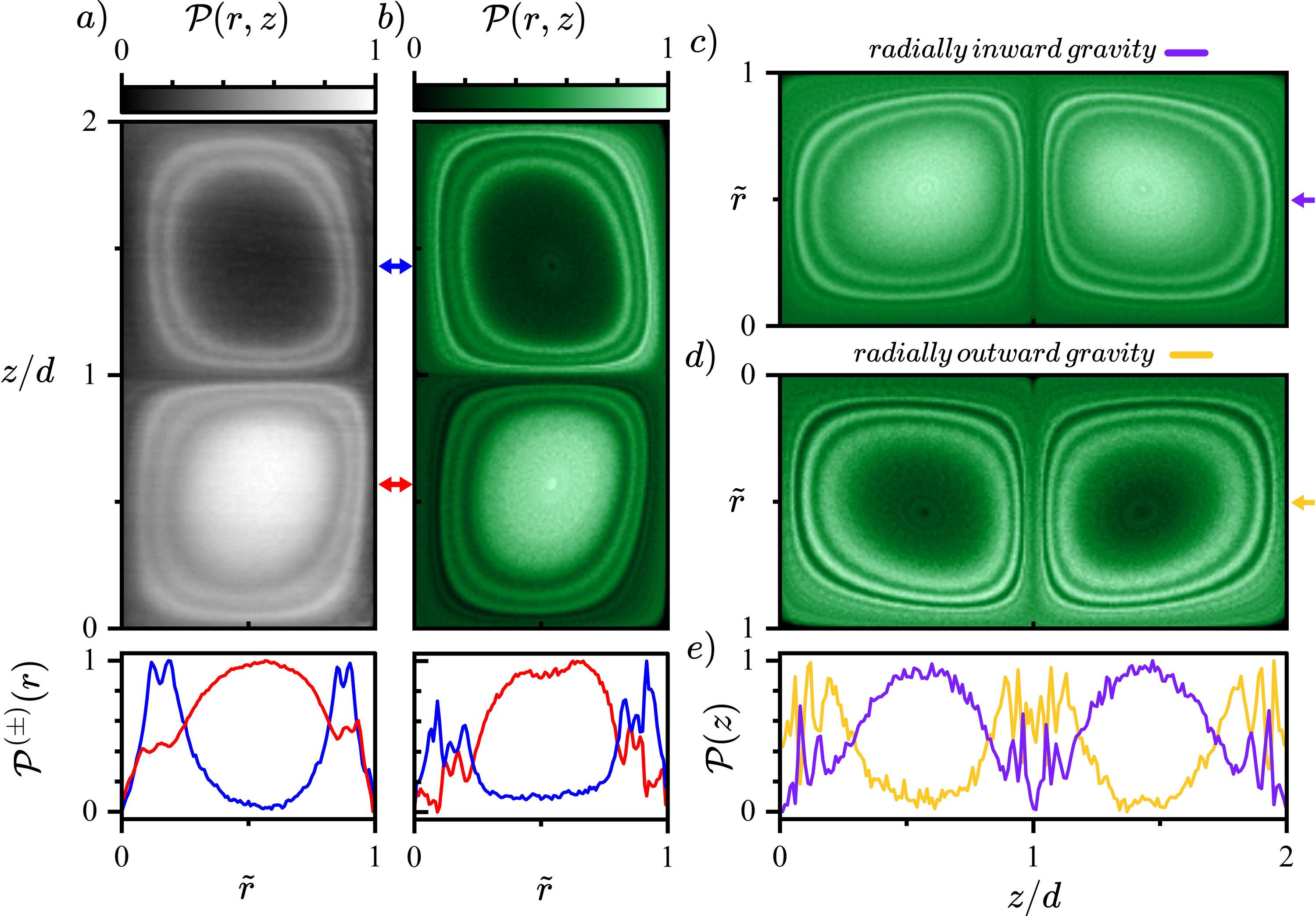}}
  \caption{Investigating the effect of the direction of the gravitational bias of microalgae. All simulated distribution maps are obtained with identical motility characteristics ($B=6\,\mathrm{s}$, $V_s=75\pm25\,\mu\mathrm{m\,s^{-1}}$, $\mathcal{D}_r=0.1\,\mathrm{rad^2\,s^{-1}}$) for identical flow conditions (small gap TC, $\Rey=388$). a) Experimentally obtained spatial distribution map with radial profiles below. b) Simulated spatial distribution map with radial profiles below. Gravity is oriented the same as in the experiments, towards $-\hat{z}$. c) Simulated spatial distribution map with the direction of gravity radially inward towards the inner cylinder ($-\hat{r}$). d) Simulated spatial distribution map with the direction of gravity radially inward towards the inner cylinder ($+\hat{r}$). e) Axial distribution profiles for the inverted gravity cases shown in (c) and (d), color-coded and indicated with arrows.}
\label{fgr:simulation_grav}
\end{figure} 

\subsection{Enforcing accumulation pattern symmetry by phototaxis}
In \S~\ref{subsec:grav_inversion} we showed that the perpendicular alignment between the axis of symmetry of the vortex structures and the graviational bias of the gyrotactic microalgae is responsible for the asymmetrical distribution patterns between CCW- and CW rotating vortices. Microalgae, such as \textit{C.~reinhardtii} used in this work, are phototactic \citep{stavis1973phototaxis}; cells orient themselves in response to light stimuli. As such, directional light can be leveraged as an additional orientational bias \citep{javadi2020photo}. Here, we attempt to elicit a radial phototactic bias by radially wrapping the TC system with a green LED strip. The microalgea in the system now experience a radial light stimulus. \\
In Figure~\ref{fgr:light}a, in absence of radial illumination, we show the characteristic asymmetric distribution pattern we have observed throughout this work for the small gap TC. Next to the spatial map $\mathcal{P}(r,z)$, the axial distribution profile $\mathcal{P}(z)$ at $\tilde{r}=0.5$ is plotted which shows the previously observed depleted vortex cores for the CCW rotating vortices and enriched vortex cores for the CW rotating vortices (Figure~\ref{fgr:simulation}a). In Figure~\ref{fgr:light}b, the radial illumination has been turned on. The previously empty CCW rotating vortex now no longer appears depleted of algae. Instead, the vortex core becomes populated, in a similar manner as the CW rotating vortex. From the corresponding axial distribution, we see that the core accumulation remains stronger in the CW rotating vortex, where the accumulation behaviour has not changed significantly compared to the experiment performed in the dark. The accumulation patterns obtained for the radially illuminated system show similarities with the accumulation patterns obtained for the artificial radially inward gravity shown in Figure~\ref{fgr:simulation_grav}c; in both cases, the vortex cores are now populated. This suggests that the radial illumination elicits a positive phototactic response which manifests as a radial outward overall orientational bias. The discrepancy between the CWW- and the CW rotating vortices likely follows from the coupling of gravitactic- and phototactic bias. In absence of flow, gravitaxis will tend to bias the microalgae to swim axially upward, while positive phototaxis will bias the microalgae to swim radially outward. In the presence of both, the orientational bias will be somewhere between axially upward, and radially outward. With flow, this balance in biases will likely remain whereby the degree of symmetry breaking is possibly tunable through the relative strength of phototaxis and gravitaxis.
\begin{figure}
  \centerline{\includegraphics[width=13.5cm]{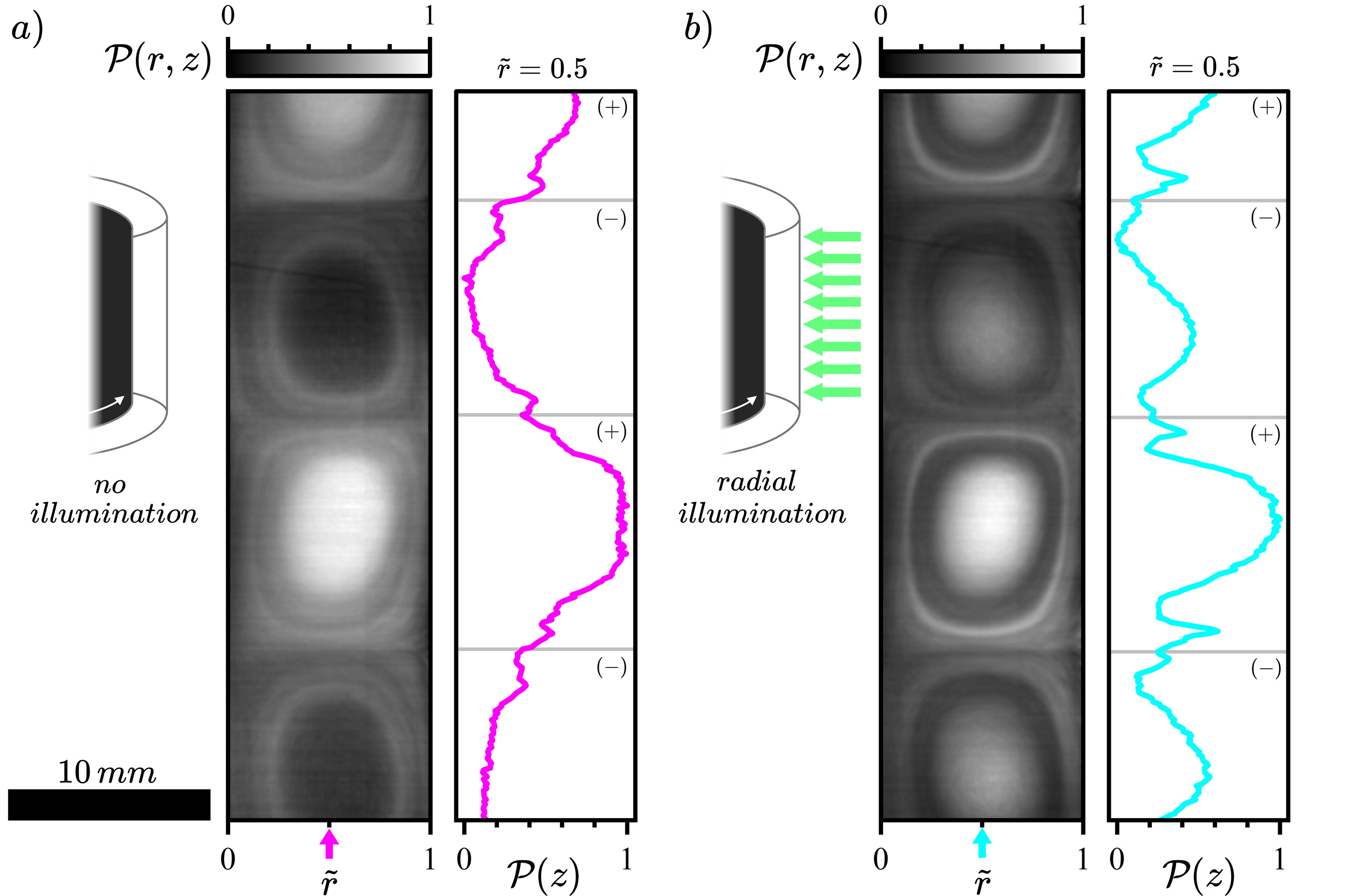}}
  \caption{The effect of radial illumination on the symmetry of accumulation patterns in CCW- and CW rotating vortices for the small gap TC operated at $\Rey=388$. Four vortices are (partially) shown. Spatial distribution maps are provided with a black-white colormap. Axial distribution profiles are provided adjacent to the spatial maps taken at $\tilde{r}=0.5$. The orientation of the vortices are denoted with $(-)$ (CCW) and $(+)$ (CW). a) Spatial distribution of microalgae in Taylor vortices without illumination, characterized by depletion of the CCW rotating vortices and enrichment of the CW rotating vortices. b)  Spatial distribution of microalgae in Taylor vortices with radial illumination (green light). Now, the previously depleted CCW rotating vortices attain a degree of enrichment in the vortex cores, increasing the symmetry of the patterns within a vortex pair. }
\label{fgr:light}
\end{figure}

\subsection{Slower swimmers form more and sharper rings}
Consider a cell with a slow swimming speed $V_s$ advected by the vortex. If its swimming speed is small compared with the local flow speed, the cell closely follow a streamline, deviating from it only slightly, so that cells accumulating on an attracting streamline would form a sharp ring. For larger swimming speeds, the cross-streamline component of swimming would produce larger spatial deviations away from the streamline, broadening the ring. To test this hypothesis, we simulate cells with different swimming speeds subject to the same flow  (small gap TC, $\Rey=388$, see Figure~\ref{fgr:simulation}a), keeping all other motility parameters fixed. \\
In Figure~\ref{fgr:simulation_Vs}a, the simulated spatial distribution map, $\mathcal{P}(r,z)$, is shown for microalgae with realistic swimming- and gravitactic characteristics; $V_s=75\pm25\,\mu\mathrm{m\,s^{-1}}$ and $B=6\,\mathrm{s}$. To focus on the deterministic dynamics, a rotational diffusion coefficient of 
$\mathcal{D}_r=0.01\,\mathrm{rad^2\,s^{-1}}$ is utilized throughout the simulations. This is tenfold smaller relative to the simulated results presented in \S~\ref{subsec:comparison_sim} and \S~\ref{subsec:grav_inversion}. Below the spatial map, radial distribution profiles are provided for the CCW- and CW rotating vortices. To focus on the ring-like structure that emerge in the outer region of the vortices, we only plot the profiles for $\tilde{r}=0-0.3$, indicated with color-coded dashed vertical lines in \ref{fgr:simulation_Vs}a. Compared to Figure~\ref{fgr:simulation}a, where $\mathcal{D}_r=0.1\,\mathrm{rad^2\,s^{-1}}$, the accumulation patterns are qualitatively equivalent: Rings appear and the accumulation structures of the two vortices are complementary. However, because of the reduction of noise in the dynamics, the emerging accumulation structures appear more smooth with larger spread between depletion valleys and accumulation peaks. In Figure~\ref{fgr:simulation_Vs}b, the swimming speed of the simulated microalgae is reduced to $V_s=25\,\mu\mathrm{m\,s^{-1}}$ whilst keeping the flow conditions and other motility characteristics identical. Compared to \ref{fgr:simulation_Vs}a, the overall accumulation behavior is the same: the CCW vortex core is depleted and the CW vortex core is enriched. The notable difference arises in the part of the flow close to the cylinder walls; more rings emergence towards the cylinder walls. Note that the position of the peaks observed in \ref{fgr:simulation_Vs}a do not change, but only become sharper. As can be seen from the radial profiles depicted below the spatial map in Figure~\ref{fgr:simulation_Vs}b, $5$ rings appear in the CCW vortex and $4$ rings appear in the CW rotating vortex. In Figure~\ref{fgr:simulation_Vs}c, the microalgae swimming speed is further increased to $V_s=10\,\mu\mathrm{m\,s^{-1}}$. In the flow towards the cylinder walls, even more rings appear. Now, we can identify $7$ rings in the CCW vortex and $6$ rings in the CW vortex. The further increased swimming speed also substantially increased the sharpness of the apparent rings as can be seen from the radial distribution profiles. These results confirm that reducing the swimming-induced drift across streamlines sharpens the rings. When this drift is sufficiently small, additional rings emerge in the outer part of the vortex on streamlines that pass close to the cylinder walls. Even in the limit of small swimming speeds, the accumulation peaks and depletion valleys of the two vortices are complementary.

\begin{figure}
  \centerline{\includegraphics[width=13.5cm]{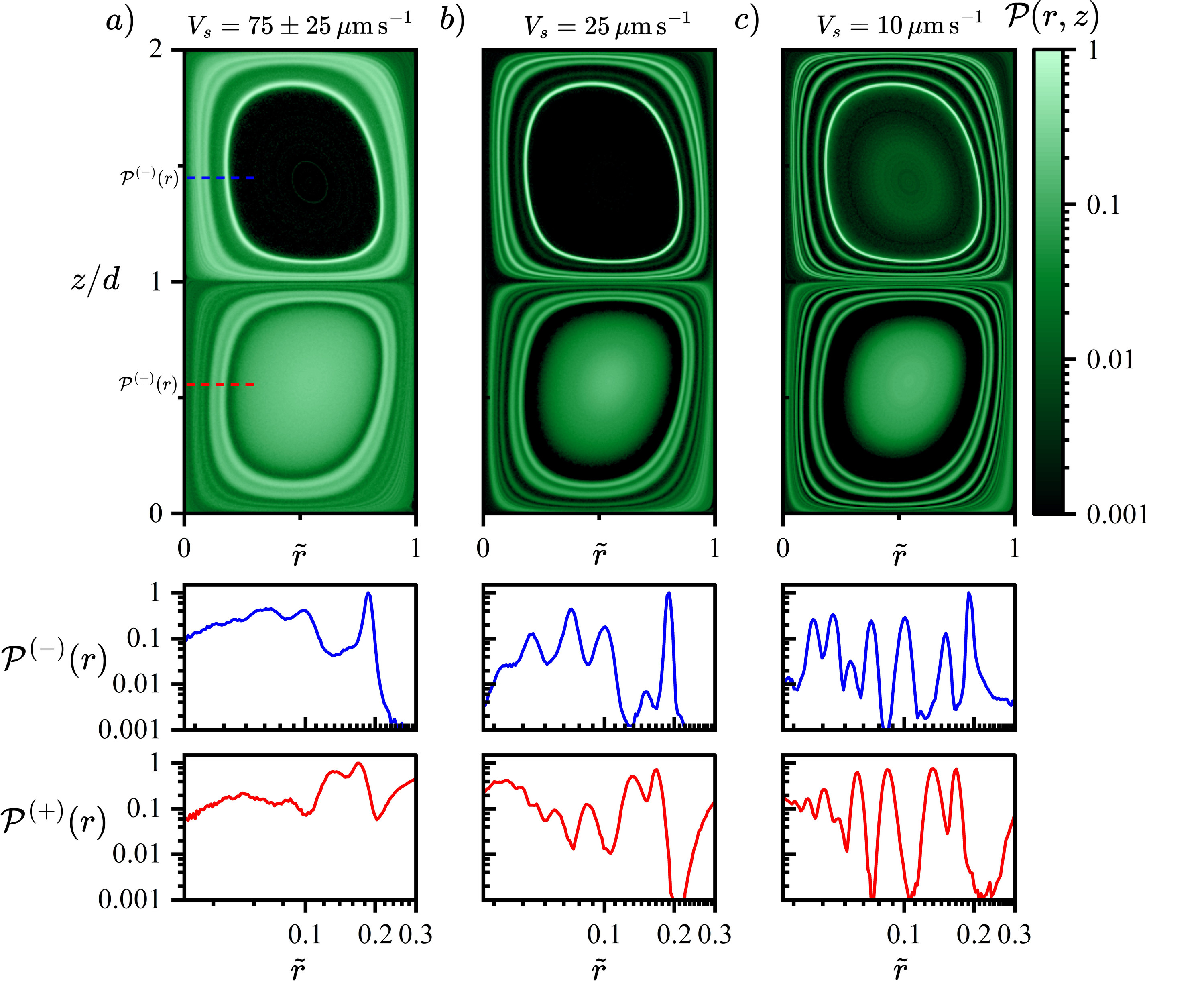}}
  \caption{Simulated microalgae distribution patterns in TVF (small gap TC, $\Rey=388$) for different microalgae swimming speeds. The distribution maps have a logarithmic scale. Below the spatial maps, the respective radial profile distribution are plotted on a logarithmic scale for $\tilde{r}=0-0.3$ to highlight the ring-like structures in the vicinity of the cylinder walls, normalized by the maximum simulated probability. The positions of the distribution profiles for the CCW- $(-)$ and the CW $(+)$ rotating vortices are denoted by the color-coded dashed vertical lines in (a). Simulations are integrated for $2000$ s. For the three swimming speed cases, the gravitactic timescale and the rotational diffusion coefficient are set constant at $B=6\,\mathrm{s}$ and $\mathcal{D}_r=0.01\,\mathrm{rad^2\,s^{-1}}$, respectively. a) Realistic swimming speed: $V_s=75\pm25\,\mu\mathrm{m\,s^{-1}}$. b) Reduced swimming speed: $V_s=25\,\mu\mathrm{m\,s^{-1}}$. c) Further reduced swimming speed: $V_s=10\,\mu\mathrm{m\,s^{-1}}$.} 
\label{fgr:simulation_Vs}
\end{figure}

\section{Conclusions}
\label{sec:conclusion}
We have studied the spatial distribution of the gyrotactic microalgae \textit{C.~reinhardtii} in Taylor vortices. Using laser induced fluoresence, we experimentally map how the algae distributes in vortices for different flow conditions. While immotile individuals distribute homogeneously throughout the flow, acting as passive tracers, motile algae induce significant heterogeneity. They self-organize in sharp ring-like structures and the accumulation patterns within a vortex pair consisting of a CCW- and a CW rotating vortex are complementary; throughout the experiments \textit{C.~reinhardtii} preferably concentrate in the vortex cores of CW rotating vortex, while the CCW rotating vortex are predominantly depleted. The complementarity extends to the ring-like structures themselves: rings in one vortex coincide with regions of depletion in the other.\\
Using a stochastic formulation of a torque-based orientational model of gyrotactic dynamics coupled to validated simulated flow fields of TVF, we are able to reproduce the distribution behavior of these algae in Taylor vortices for both TC configurations used throughout this work. The validated stochastic model is subsequently used to further investigate the origin of the accumulation patterns.\\ By artificially changing the direction of gravity, we find that the asymmetrical complementary spatial distribution of vortices within a single vortex pair arises because of the gravitational bias of gyrotactic algae: The Taylor vortices are symmetric over a radial plane. The overall symmetry of the system is broken by the axial gravitational bias. By setting the direction of gravity to be aligned with the plane of symmetry of the vortex structures, either radially inward or outward, perfectly symmetrical distribution patterns are obtained through simulations. \\
By illuminating the TC system radially with green light, a phototactic radial bias is introduced in the dynamics which recovers some of the symmetry of accumulation within a vortex pair; whereas vortex cores for the CCW rotating vortex are consistently depleted of microalgae in the unilluminated case, radial illumination triggers microalgae to preferably sample the vortex core in a similar manner to the microalgae trapped in the CW rotating vortex, albeit marginally weaker, likely because gravity still affects the orientational dynamics; the bias is not exactly radial. Comparisons between the light experiments with the simulations where the direction of gravity is artificially changed suggests that the phototactic response is positive; microalgae are biased towards the light.\\
Simulations of microalgae with slower swimming speeds increase the sharpness of the observed rings as the swimming induced cross-streamline drift along a streamline becomes smaller. Moreover, the slower swimming speed produces additional rings near the cylinder walls. The complementary nature of the accumulation patterns persists as $V_s\rightarrow0$. \\
Although the simulations produced the observed patterns, several questions remain open. Why do the microalgae self-organise into ring-like structures? What sets the number and position of rings? How do the accumulation patterns depend on the reorientation timescale $B$? The sharpness and large number of rings that appear for $V_s\rightarrow0$ offers a clue: in this limit, simulated microalgae closely follow streamlines so the selection of particular streamlines must follow from the orientational dynamics along closed streamlines. In our next work, we develop this streamline approach which allows us to determine the orientational states of microalgae per streamline, and determine its stability formally to provide a detailed explanation behind the emergence of our observations. \\
The experiments presented here have focused on diluted suspensions such that microalgae do not interact and such that the underlying flow is unaffected. At higher concentrations of microalgae, gyrotaxis can induce bioconvective effects driven by an increased local density of algae. At higher concentrations, sufficiently dense accumulation due to gravitactic preferential accumulation may destabilize the flow that organizes it, which may fundamentally affect flow characteristics such as a shift in the stability criterion of Taylor vortices, or completely new flow states. \\
This work has focused on Taylor vortices which are temporally invariant and axisymmetric. With the TC facility, it is possible to reach flow states time-dependent and non-axisymmetric which begs the question whether accumulation persists in temporally and spatially varying vortices for example found in wavy Taylor vortex flow or turbulent Taylor vortices. \\
The microalgae used in this work, \textit{C.~reinhardtii}, is approximately spherical. Many species found in nature are non-spherical, for example various motile species are elongated which introduces dynamics that are modulated by the strain rate of the vortical flow. This may significantly affect the dynamics and the consequential manner in which microalgae cluster in vortical flows \cite{barry2015shear,borgnino2018gyrotactic}. \\
Taylor vortices are among the most quintessential flows in fluid mechanics, and the gyrotactic microalgae \textit{C.~reinhardtii} is regarded as one of the simplest biolgical swimmers. Together, they produce remarkably striking heterogeneity characterized by sharp rings and complementary patterns between neightbouring vortices. This work demonstrates that vortical flows are not simply a background against which biological cells live, but an active agent that organizes and shapes where they go and don't go, with consequences for ecology at various scales.

%\backsection[Supplementary data]{\label{SupMat} At this point, I have no appendices}

\backsection[Acknowledgements]{The authors thank Edwin Overmars for his support with the optical measurements, Jeroen Koning for the design and fabrication of the Taylor-Couette system and Sowmya Kumar and Ning Ji for their help in the lab.}

\backsection[Funding]{This work is supported by the European Research
Council (ERC) under the European Union's Horizon Europe research and
innovation programme through the Consolidator Grant Flow4Algae (grant
agreement No.~101045302, doi:10.3030/101045302). Funded by the European
Union. Views and opinions expressed are however those of the author(s) only
and do not necessarily reflect those of the European Union or the European
Research Council Executive Agency. Neither the European Union nor the
granting authority can be held responsible for them.}

\backsection[Declaration of interests]{The authors report no conflict of interest.}

%\backsection[Data availability statement]{The data that support the findings of this study are openly available in [repository name] at http://doi.org/[doi], reference number [reference number]. See JFM's \href{https://www.cambridge.org/core/journals/journal-of-fluid-mechanics/information/journal-policies/research-transparency}{research transparency policy} for more information}

%\backsection[Author ORCIDs]{Authors may include the ORCID identifers as follows.  F. Smith, https://orcid.org/0000-0001-2345-6789; B. Jones, https://orcid.org/0000-0009-8765-4321}

%\backsection[Author contributions]{J.W. Hurkmans performed simulations, and drafted the manuscript. All Authors revised the manuscript.}

%\appendix

%\section{}\label{appA}

\bibliographystyle{jfm}
\bibliography{jfm_sorted}

\end{document}